\documentclass[preprint,12pt]{elsarticle}

\makeatletter
\def\ps@pprintTitle{%
  \let\@oddhead\@empty
  \let\@evenhead\@empty
  \let\@oddfoot\@empty
  \let\@evenfoot\@oddfoot}
\makeatother

\usepackage{natbib,geometry,graphicx,hyperref}
\usepackage{amssymb,amsmath,xspace,tabularx,floatrow}
\usepackage{multicol} 
\usepackage{stfloats}
\usepackage{siunitx}
\usepackage{rotating}
\usepackage[version=4]{mhchem}

\usepackage{lineno}

\usepackage{color}

\def\kr{\ce{^{83{\rm m}}Kr}\xspace}
\def\rb{\ce{^{83}Rb}\xspace}

\biboptions{numbers,sort&compress}

\journal{Applied Radiation and Isotopes}

\begin{document}

\begin{frontmatter}

\title{Absolute gas counting of short-lived \kr activity}

\author{R.~Bunker\fnref{sno}}
  \fntext[sno]{Presently at SNOLAB}

\author{B.\,R.~Hackett\corref{cor1}}
 \ead{brianne.hackett@pnnl.gov}
 \cortext[cor1]{Corresponding author}

\author{B.\,A.~VanDevender}
\author{J.~Bowen\fnref{DC}}
 \fntext[DC]{Presently contractor support to NNSA Office of Nuclear Forensics}
\author{B.~Glasgow}
\author{T.\,W.~Hossbach}
\author{E.\,C.~Morrison}
\author{E.\,K.~Mace}
\author{C.\,E. Aalseth}
\author{A.\,W.~Myers}
\author{N.~Uhnak}

\address{Pacific Northwest National Laboratory, 902 Battelle Blvd, Richland, WA 99352, USA}

\begin{abstract}
We report a technique for the determination of the absolute activity of \kr delivered into a vacuum environment by a source of \rb held in a zeolite matrix. The absolute \kr activity is determined via length-compensated proportional counting of the \kr decays. Our results represent the first application of this absolute gas counting technique to measurement of such a short-lived decay.  The absolute activity of the \rb is determined by counting its gamma emissions with a high-purity germanium detector.  Knowledge of both absolute activities allows a determination of the efficiency with which krypton emanates from the zeolite matrix: $97.5 \pm 4.3$\%, consistent with 100\% into vacuum. The uncertainty is dominated by the uncertainty in the branching ratio of the $\rb \to \kr$ decay.

\end{abstract}


\end{frontmatter}

\section{Introduction}\label{sec:intro}

The metastable krypton isomer \ce{^{83{\rm m}}Kr} is an ideal source of low-energy electrons for calibration. It decays to the ground state \ce{^{83}Kr} through two sequential transitions with energies \SI{32.2}{\kilo\electronvolt} and \SI{9.4}{\kilo\electronvolt}~\cite{MCCUTCHAN2015201}, both of which are highly converted resulting in a series of keV-scale electrons~\cite{Picard:1992ys,Altenmuller:2020aa}. It has a \SI{1.862}{\hour} half-life~\cite{Sentkerestiova:2018aa} and is conveniently produced by its longer-lived (\SI{86.2}{\day} half-life) \ce{^{83}Rb} progenitor~\cite{MCCUTCHAN2015201}. Furthermore, because the \ce{^{83}Kr} ground state is a stable noble gas, there are neither radiological nor chemical complications with its deployment in detectors. Combined, these properties make \ce{^{83{\rm m}}Kr} a preferred calibration source in a variety of experiments including direct dark-matter-detection experiments with noble liquid targets~\cite{Kastens:2010uq, Kastens:2009fk, Lippincott:2010kx, Manalaysay:2010uq, Darkside50, XENON1T-recon, XENONnT-recon} and neutrino mass measurements by the tritium-endpoint method~\cite{Kraus:2005fv, Aseev:2011fk, Aker:2022um}.

Many experiments to directly detect particle dark-matter candidates use large liquid noble (argon or xenon) targets~\cite{LUX1,Darkside50,DarkSide20k,XENON1T-result,XENONnT-ER,XLZD,LZ2,PANDAX2}. The signature of dark matter interactions in those detectors is a low-energy nuclear recoil. Large detectors are not efficiently calibrated with low energy sources placed outside of them due to strong attenuation through the noble liquid target. Radioactive \ce{^{83{\rm m}}Kr}, on the other hand, can be entrained and liquefied with the target noble gas and therefore calibrate throughout the full volume. The short half-life is ideal: the detector can be regularly calibrated with a source that decays quickly away and does not provide a background during dark-matter exposure runs. Contamination via release of the longer-lived \ce{^{83}Rb} parent has been shown to be negligible for sources following the recipe used in the present work where \ce{^{83}Rb} is implanted in zeolite beads~\cite{Hannen:2011fk}, though radon emanation from zeolites can cause problematic backgrounds if not mitigated~\cite{Kastens:2010uq}.

The most sensitive way to directly determine the absolute scale of neutrino mass is the tritium-endpoint method~\cite{Formaggio:2021tx}. The tritium-endpoint method consists of measuring the highest energy electrons emitted in the beta decay of tritium (\ce{^3H} $\to$ \ce{^3He+} $e^- \overline{\nu}_e$) and fitting the shape of the spectrum in that region with the antineutrino mass as a free parameter. The \SI{18.6}{\kilo\electronvolt} tritium endpoint is commonly calibrated by the \SI{17.8}{\kilo\electronvolt} K-shell conversion electron associated with the \SI{32.2}{\kilo\electronvolt} transition of the \ce{^{83{\rm m}}Kr} isomer. All modern experiments use gaseous tritium sources compatible with the noble gas nature of krypton. The \kr sources used by the Project~8 experiment~\cite{Asner:2015fk,Ashtari-Esfahani:2023aa, Ashtari-Esfahani:2024aa} are prepared identically to the one evaluated in this work, as are sources used by the He6-CRES experiment~\cite{Byron:2023aa} in its search for beyond-Standard Model extensions of the weak interaction.

The emanation of \kr from zeolite is sensitive to how a source is prepared, stored and used. Project~8 and He6-CRES need sources that emanate \kr efficiently into the vacuum environment required by cyclotron radiation emission spectroscopy (CRES)~\cite{Monreal:2009za}. V\'{e}nos et al.~\cite{Venos:2014aa} measured the retention of \kr in zeolite beads by in-situ gamma-ray spectroscopy; emanation is the complement of retention. They showed that it depends on the zeolite type, on heating and pumping, and on the gas environment and exposure history. For example, a freshly prepared source in 5A zeolite held in air emanates with an efficiency of about 80\% or more, but that falls to about 15\% in a few days and then to less than 10\% after a month, most probably because the zeolite adsorbs water vapor, and possibly other components of air. Heating the source and placing it in vacuum restores substantial emanation, which persists in vacuum or dry gases. Here we report a source preparation procedure, based on the recipe of Ref.~\cite{Venos:2005vn} and extended by a vacuum-conditioning step, in which the zeolite is baked under vacuum and purged repeatedly with helium, and then stored sealed under vacuum until it is used. We directly measure the emanation efficiency into vacuum and find it consistent with 100\%.

Directly determining the emanation efficiency requires knowing the absolute strength of the \kr source. We present here a way to do so with the method of unequal-length proportional counters~\cite{Williams:2013aa}. That method was originally developed to support measurements of \ce{^{37}Ar} in samples taken as part of an on-site inspection of a suspected underground nuclear test site~\cite{Williams:2016ab,Williams:2017aa}.

\section{Methods}\label{sec:methods}

To determine the source's emanation efficiency, we compare a measurement of its \rb activity to a measurement of the emanated \kr activity. The precision of this comparison is ultimately limited by the $\rb \to \kr$ branching ratio uncertainty, which is 3.9\% at 1$\sigma$ confidence \cite{Sefcik:2023fdn}. We targeted $\mathcal{O}($1\%$)$ precision for measurement of the \rb and \kr activities such that their contributions to the overall uncertainty budget would be subdominant to the branching ratio uncertainty. Such precise determination of the \rb activity was possible via gamma spectroscopy with a high-purity germanium (HPGe) detector, which is described in  Sec.~\ref{sec:source_production} together with details of the source production. 

To determine the \kr activity, we used a set of (internal-source) proportional counters.  
The three counters, described in Ref.~\cite{Williams:2013aa} have unequal lengths but are otherwise of identical construction. 
As a result, the count rate is linearly proportional to the loaded gas volume such that the specific activity of a gas source can be determined from the linear trend measured across the three counters.  Loading and measurement of an emanated \kr sample using these counters is described in Secs.~\ref{sec:kr_sample_prep} and \ref{sec:prop_counting}, respectively.
This method is known as length-compensated proportional counting, or Absolute Gas Counting (AGC). The AGC measurement capability at Pacific Northwest National Laboratory (PNNL) uses ultra-low-background proportional counters (ULBPCs)~\cite{aalseth2009,AALSETH2013151}, making it possible to perform \textit{low-level} gas counting (see, e.g., Refs.~\cite{HALL2016187, MACE20179, MACE2016122, Williams:2016ab, Williams:2017aa}). Here, we apply the AGC technique for the first time to the measurement of \kr.

\subsection{Source production and measurement}\label{sec:source_production}

Three sources were manufactured at PNNL during the week of July 16--20, 2018. The parent \ce{^{83}Rb} isotope was obtained through the United States Department of Energy Isotope Program. We received \SI{2.63}{\milli\liter} of stock solution with a \ce{^{83}Rb} radioconcentration of \SI{211.6}{\mega\becquerel\per\milli\liter} in a 0.1\,M HCl matrix, corresponding to a total \ce{^{83}Rb} activity of \SI{557}{\mega\becquerel} (referenced to July 9, 2018 at 8:00 am EDT). Approximately 5\% of the solution was set aside and the remainder was split into roughly equal thirds. The source used in the measurements reported here was derived from 0.8039(1)\,g of the stock solution.

The zeolite is from the same production batch used in reference~\cite{Venos:2005vn}. Individual beads are \SI{2}{\milli\meter} in diameter with pore diameters of \SI{0.5}{\nano\meter}. Upon receipt at PNNL, as a precaution to remove any volatile compounds, they were baked in air at \SI{110}{\degreeCelsius} for one hour, \SI{320}{\degreeCelsius} for four hours, and \SI{110}{\degreeCelsius} overnight (about 14 additional hours). After this initial bake, they were stored in ambient atmosphere for 17 months before use in this batch of sources; the source was subsequently conditioned under vacuum, as described below. They are expected to remain free of volatile compounds after the initial bake. The source used 1.5108(1)\,g of zeolite beads.

The aliquot of solution was reduced to about \SI{0.2}{\milli\liter} on a hot plate and then carefully transferred drop-wise onto the zeolites with a pipette. Zeolites were contained in a quartz boat. Any time they became saturated the entire boat was inserted into a tube furnace at \SI{105}{\degreeCelsius} under a gentle flow of nitrogen gas to dry before continuing. To extract \ce{^{83}Rb} left behind on the vial, several rinses were performed with \SI{0.2}{\milli\liter} of 0.1\,M HCl and transferred to the zeolites in the same manner. The zeolites were dried in the tube furnace for four hours and transferred to the source cell described below. Radiological surveys of the workspace upon completion indicate that on order 1\% of the activity is lost in the process, retained in the quartz boat, vial and pipette.

\begin{figure}
    \centering
    \includegraphics[width=0.35\textwidth]{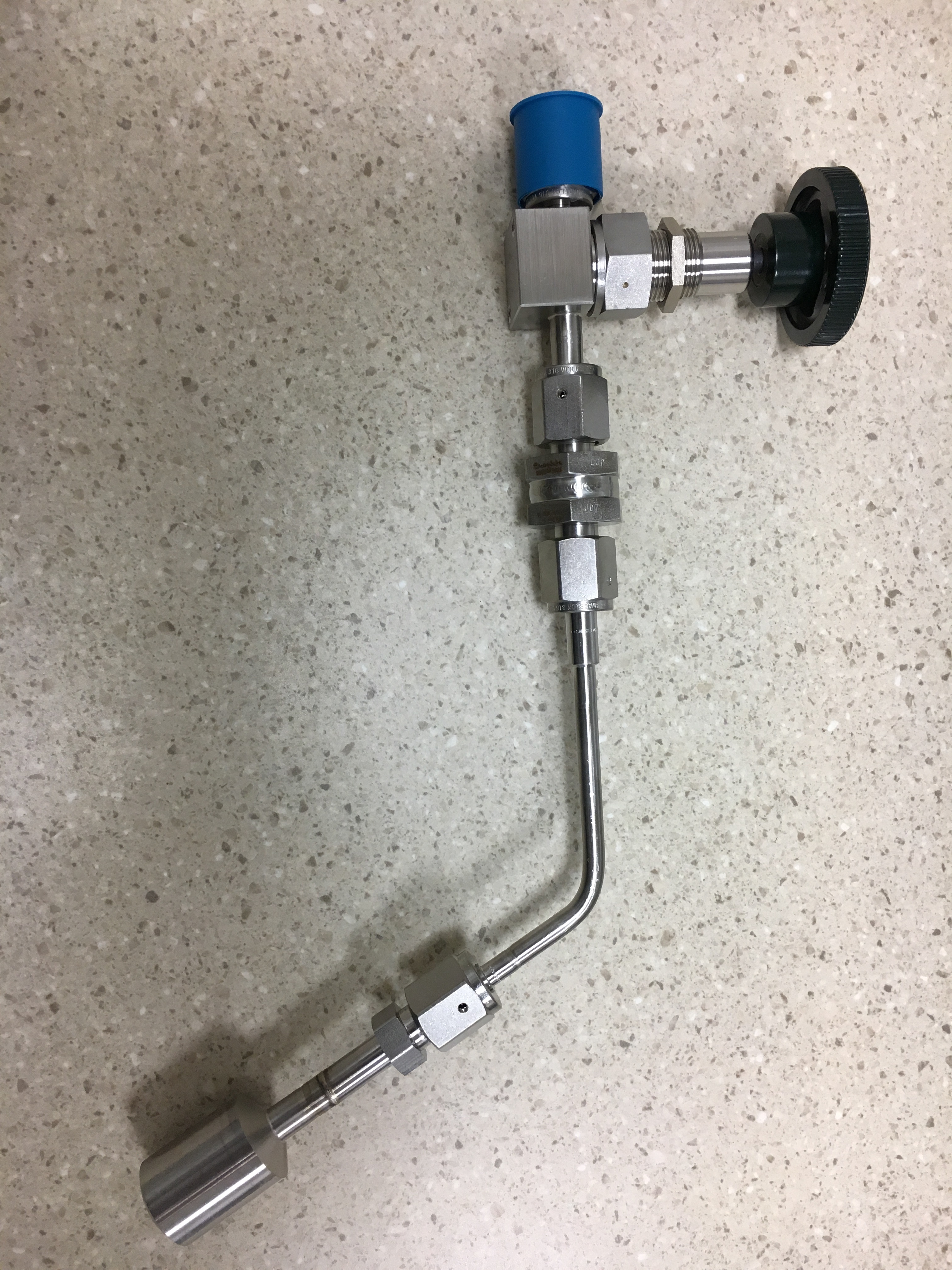}
    \includegraphics[width=0.33\textwidth]{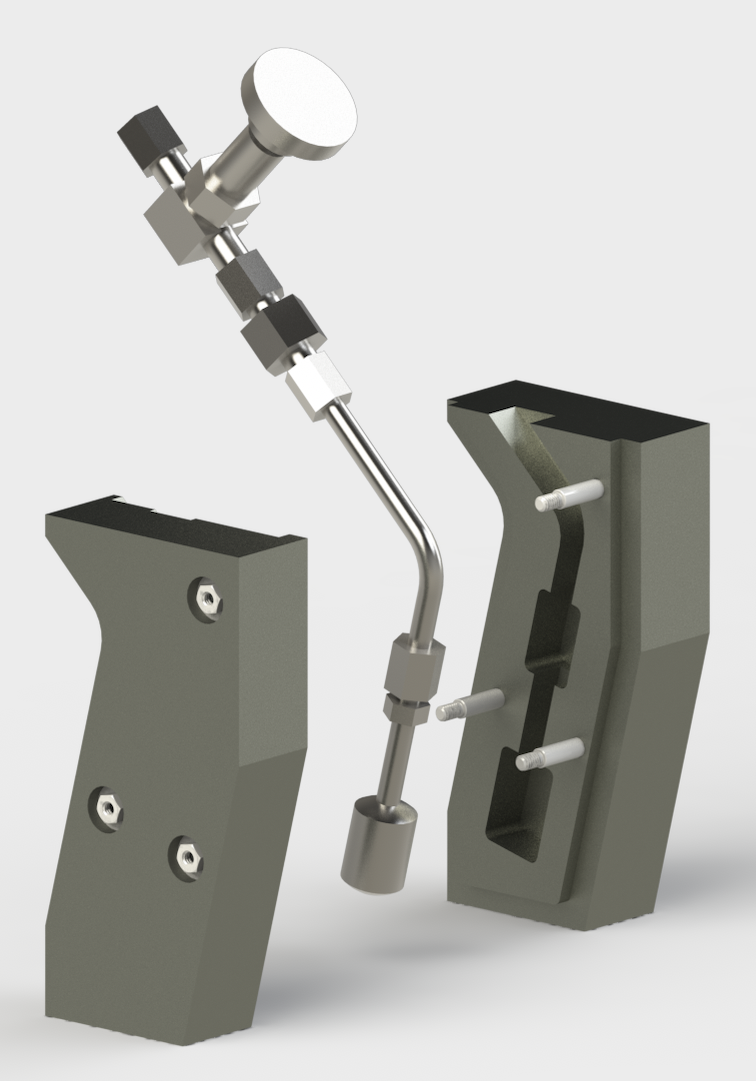}
    \caption{A photo of the source assembly (left), and an exploded CAD rendering of the lead shield used to safely handle the source (right). From bottom to top, a cell containing the \ce{^{83}Rb}-implanted zeolite connects via a bent stainless-steel tube to an all-metal filter and a bellows-sealed valve.}
    \label{fig:source_assy}
\end{figure}

\begin{figure}[t!]
    \centering
    \includegraphics[width=0.475\textwidth]{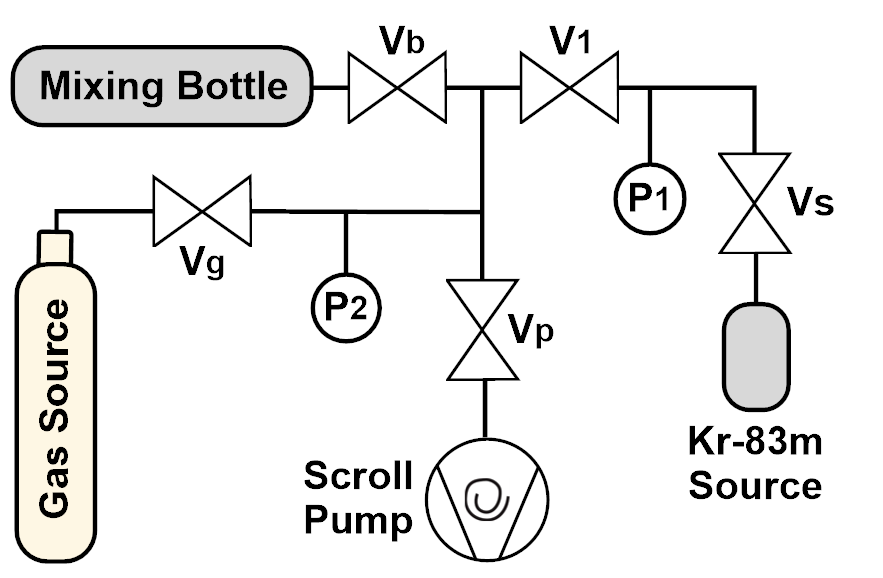}
    \caption{Diagram of the gas manifold used to mix \kr and P-10 count gas prior to loading into counters. The \kr source and valve V\textsubscript{s} correspond to the assembly in Fig.~\ref{fig:source_assy}. The gas source was interchangeable among P-10, He, and N$_2$. Vacuum gauge P\textsubscript{1} (a diaphragm manometer, calibrated against a precision absolute pressure transducer) was used for the volume calibrations, while high-pressure gauge P\textsubscript{2} (an MKS 750C Baratron) was used only to load P-10 to an approximate target pressure in the mixing bottle.}
    \label{fig:manifold}
\end{figure}

The source assembly\footnote{The assembly consists of Swagelok parts SS-4CS-TW-10 (sample cell), 6LV-4-HVCR-1-6TB7 (male VCR fitting), 6LV-4-VCR-3-4TB3 (female VCR fittings), SS-4FWS-VCR-05 (filter), SS-4BW-V51 (valve), and NI-4-VCR-2-VS (gaskets).} is shown in Fig.~\ref{fig:source_assy}.
The \ce{^{83}Rb}-implanted zeolite beads were inserted into a \SI{10}{\centi\meter^3} sample cell welded to a gland with a standard VCR fitting. The cylinder was packed with approximately \SI{0.5}{\gram} of coarse (\numrange{9}{30}\,\SI{}{\micro\meter}) quartz wool 
to prevent the zeolites from shifting and potentially creating dust under normal handling. A custom bent stainless-steel tube with VCR fittings connects the cell to a \SI{0.5}{\micro\meter} filter, which serves as a secondary defense against zeolite dust that might interfere with valve operation or transmit \ce{^{83}Rb} into the system being calibrated. The bend in the tube prevents an unshielded line of sight from the zeolite through the top of the lead shield used for handling the source. A bellows-sealed valve caps the assembly; it is the connection point to any system into which \ce{^{83{\rm m}}Kr} is emanated. That is valve V\textsubscript{S} in Figure~\ref{fig:manifold}.

Although the zeolite was baked upon receipt to remove volatiles, it adsorbed water and other air components during subsequent storage and processing. To condition the source for vacuum operations, it was further baked under vacuum for 96~hours. The source was heated to \SI{200}{\degreeCelsius} and evacuated with a turbomolecular pump for the first 48~hours. During the second 48~hours, the source (still at \SI{200}{\degreeCelsius}) was repeatedly flushed with helium gas by cycling the pressure approximately 100 times from 760\,Torr to $\sim$10\,mTorr, thereby encouraging displacement of any residual gas trapped in the zeolite. 
At the end of the procedure, the bellows valve was closed
and the source was stored under vacuum.

The \ce{^{83}Rb} activity of the source was determined by counting with a high-purity germanium detector described along with the analysis procedure in reference~\cite{Finn}.
A background-subtracted weighted mean of the three most prominent gamma lines (520.4, 529.5, and 552.5~keV~\cite{Sefcik:2023fdn}) yielded a total \ce{^{83}Rb} activity  of 147.3$\pm$1.4\,MBq (referenced to July 9, 2018 at 8:00 am).

\subsection{\kr gas sample prep}\label{sec:kr_sample_prep}

Precise determination of the \kr activity using the AGC method requires a carefully quantified preparation and transfer of the \kr sample from the source to the AGC counters. This section describes those procedures.

To ensure that each of the three unequal-length proportional counters was loaded with a volume-representative amount of \kr, we premixed \kr from the source with P-10 (90\% argon, 10\% methane) count gas in a dedicated mixing bottle using the gas manifold shown in Fig.~\ref{fig:manifold}. All volumes
were first flushed out by cycling the pressure from 760\,Torr to a few Torr ten times using helium gas. Following an overnight pump out to a base pressure of order 0.01\,Torr,
the source was allowed to emanate \kr into the manifold and mixing bottle---valves V\textsubscript{g}, V\textsubscript{p} closed and the others open in Fig.~\ref{fig:manifold}. Emanation occurred over a period of 27.7\,hours, corresponding to more than fourteen \kr half-lives (1.862\,hours~\cite{Sentkerestiova:2018aa}), so the \kr in-growth had reached more than 99.99\% of its quasi-equilibrium value; the slow decay of \rb over this period (0.9\%) is included in Eq.~\ref{eq:expected}. Release of \rb from sources made by this recipe is negligible~\cite{Hannen:2011fk}, so the \kr captured in the mixing bottle is due to emanation alone. The mixing bottle valve (V\textsubscript{b}) was then closed, thereby capturing a well-defined fraction of the total emanated \kr and effectively ending the emanation period at $t_{0} = $ 11:15 am PDT on May 1, 2019. In our analysis in Sec.~\ref{sec:results}, all rates are decay-corrected to this reference time $t_{0}$. The source was valved out (V\textsubscript{s} closed) and the residual \kr in the gas manifold was flushed out with repeated pressure cycles. The mixing bottle was then loaded with approximately 4\,atm of P-10 count gas (by opening V\textsubscript{g} and then V\textsubscript{b}). To ensure a homogeneous concentration of \kr in the P-10, the \kr and P-10 were allowed to mix inside the mixing bottle for 1\,day. Finally, the mixture was loaded into the proportional counters to a pressure of approximately 3\,atm using a different gas manifold designed for precision loading of these counters, and \kr decays were subsequently measured (as discussed in the next section).

Important estimates from this sample preparation and transfer procedure are the fraction of emanated \kr captured in the mixing bottle and the total gas volume of the mixture in the bottle. These quantities will be used in Sec.~\ref{sec:results} to convert the AGC measurement of the \kr activity per cm$^{3}$ of gas mixture (specific activity) to the activity of the total \kr sample (absolute activity), which is the measurement needed for comparison to the \rb activity. 

The mixing bottle fraction $f_{b}$ is the ratio of the mixing bottle volume to the total volume into which the \kr was emanated, which included the mixing bottle, the manifold, and the source.  Table~\ref{tab:volumes} summarizes the various volume calibrations and the resulting value of $f_{b}$.  The volume of the mixing bottle and the manifold had previously been calibrated using nitrogen gas, in which the pressure in a well-calibrated reference volume (attached to the manifold in place of the \kr source) was compared to the lower pressure measured after that same gas was allowed to expand to the larger combined volume of the reference and the volume to be calibrated. These calibrations then served as references for calibration of the source volume and the connecting volume between V\textsubscript{1} and V\textsubscript{s}, using a similar procedure. Pressures for these calibrations were read with gauge P\textsubscript{1}\footnote{Vacuum Research model 912261 diaphragm manometer, calibrated against a Paroscientific Digiquartz absolute pressure transducer (0--30\,psia). Gauge P\textsubscript{2} is an MKS 750C Baratron.}. The final bottle pressure was measured on the loading manifold with the precision transducer described below, so pressures read with P\textsubscript{2} do not enter the analysis. Note that the manifold and source volume calibrations account for the open volumes of valves V\textsubscript{1} and V\textsubscript{s}, respectively, while the open volume of V\textsubscript{b} is negligible compared to the large volume of the mixing bottle.

\begin{table*}
   \centering
   \caption{Summary of volume calibrations and measurements used to quantify the fraction ($f_b$) of the emanated \kr sample captured in the mixing bottle and the total volume of the \kr and P-10 gas mixture ($v_{\mathrm{total}}$). These quantities are used in Sec.~\ref{sec:results} to calculate the source's absolute \kr activity from a measurement of the mixture's specific activity.\label{tab:volumes}}
\renewcommand{\arraystretch}{1.25}
\begin{tabular}{lll}
\hline \hline
  Quantity & Value & Note \\
  \hline
  \kr fraction ($f_{b}$) & 94.645$\pm$0.020\%& \small{$=v_{b}/(v_{b}+v_{m1}+v_{s})$}\\
  Total gas vol ($v_{\mathrm{total}}$) & 3165.0$\pm$8.7\,cm$^3$ & \small{$=(v_{b}+v_{m2}+\sum_{n=1}^{3}v_{n})(PT_{0}Z_{0}/P_{0}TZ)$}\\
  Mix manifold vol ($v_{m1}$) & 31.571$\pm$0.057\,cm$^3$ & \small{between Fig.~\ref{fig:manifold} valves V\textsubscript{g}, V\textsubscript{p}, V\textsubscript{b}, V\textsubscript{s}}\\
  Mixing bottle vol ($v_{b}$) & 858.09$\pm$3.04\,cm$^3$ & \\
  \kr source vol ($v_{s}$) & 16.982$\pm$0.044\,cm$^3$ & \small{includes volume of open valve V\textsubscript{s}}\\
  Manifold volume ($v_{m2}$) & 21.64$\pm$0.51\,cm$^3$& loading manifold\\
  Counter 1 vol ($v_{1}$) & 67.558$\pm$0.068\,cm$^3$& via displacement method \cite{Williams:2013aa}\\
  Counter 2 vol ($v_{2}$) & 84.371$\pm$0.092\,cm$^3$& via displacement method \cite{Williams:2013aa}\\
  Counter 3 vol ($v_{3}$) & 100.59$\pm$0.11\,cm$^3$& via displacement method \cite{Williams:2013aa}\\
  Load pressure ($P$) & 2266.8$\pm$0.5\,Torr& \small{loading manifold  precision transducer}\\
  Load temperature ($T$) & 295.63$\pm$0.05\,K & loading manifold sensor\\
  
  \hline \hline
\end{tabular}
\end{table*}

The manifold used to load the proportional counters was equipped with a high-precision pressure transducer\footnote{Series 2000, 0--200 psia absolute pressure transducer from Paroscientific, Inc.; \url{https://paroscientific.com/}.}, which enabled more precise determination of the total volume of gas ($v_{\rm{total}}$) in the mixing bottle than could be measured with the mixing manifold's high-pressure gauge (P\textsubscript{2} in Fig.~\ref{fig:manifold}). To load the counters, the loading manifold and counters were flushed out via repeated pressure cycles and evacuated.  The contents of the mixing bottle were then allowed to expand into the combined volume of the mixing bottle, the loading manifold, and the three counters. The total volume of gas, referenced to standard temperature and pressure (STP)\footnote{IUPAC Gold Book STP; \href{https://doi.org/10.1351/goldbook.S06036}{doi.org/10.1351/goldbook.S06036}.}, could then be determined from measurements of the load pressure and temperature and prior calibrations of the mixing bottle, counters, and loading manifold volumes.  These volumes, the load pressure and temperature, and the resulting total gas volume are also summarized in Table~\ref{tab:volumes}.

\subsection{Measurement of \kr sample}\label{sec:prop_counting}

After loading with the \kr and P-10 gas mixture, we operated the three unequal-length counters in the PNNL Shallow Underground Laboratory~\cite{shallow-lab} inside a low-background shield consisting of layers of copper, lead, and borated polyethylene, all surrounded by an active cosmic-ray muon veto~\cite{Seifert2013}. This low-background counting system reduces the event rate from external sources of background to 100--200 events per day in each proportional counter, making it possible to record a nearly background-free \kr spectrum.  The counters were biased and their energy scales were calibrated using 59.5\,keV gamma rays from an $^{241}$Am source. Measurement of \kr decays then occurred over a period of 5 hours (on May 2, 2019), during which the \kr activity far exceeded the background level. We continued to operate the counters for one month. After 1.5~days, the \kr activity was significantly below counter backgrounds such that the subsequent four weeks of data could be used to confirm that the counter backgrounds for this gas load were consistent with previously measured levels.

\begin{figure}[t!]
   \centering  
   \includegraphics[width=0.6\textwidth]{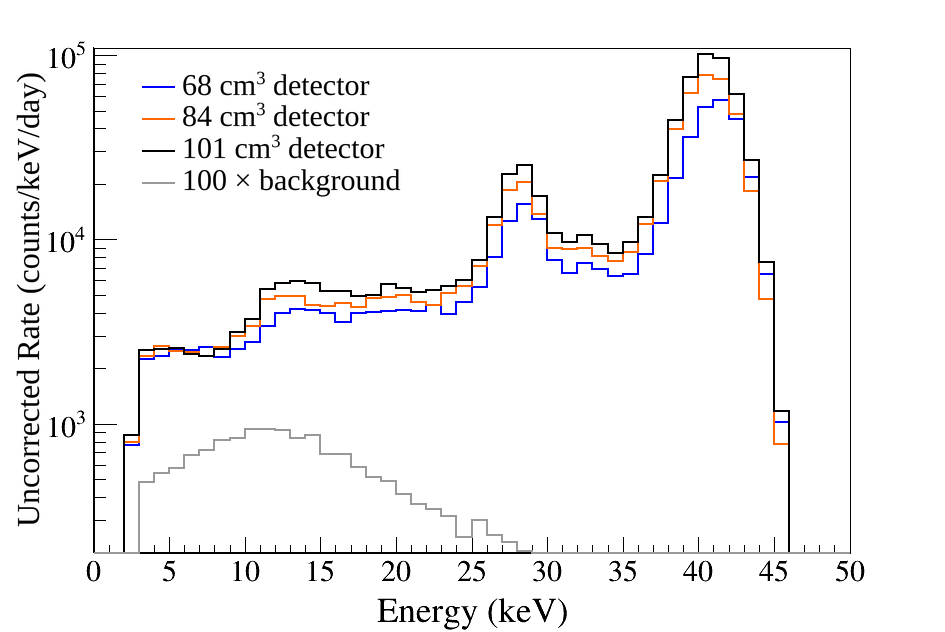}
   \caption{\kr decay spectra measured in the unequal-length proportional counters (68, 84, 101 cm$^3$ counters), compared to a typical background for the 101 cm$^3$ counter. Spectra from the first 5\,h of data taking. The background is multiplied by a factor of 100 to put it on a comparable scale. The \kr rates are ``uncorrected'' because the dead-time model described in Sec.~\ref{sec:prop_counting} has not been applied.}
   \label{fig:3detcomp}
\end{figure}

Spectral analysis of the counter data follows the methods described in Refs.~\cite{aalseth-PSD,AALSETH2013151}. Events coincident with activity in the muon veto are rejected, as are pulse shapes inconsistent with being proportional counter events (e.g., power supply noise glitches). Signal events from \kr decays that deposit energies in the analysis region of interest (ROI) are retained with over 99.9\% efficiency. We define our ROI from 3--50\,keV.  Figure~\ref{fig:3detcomp} compares the residual spectra measured in the three counters to a typical background spectrum from the largest counter when loaded only with P-10. 

The \kr decay proceeds via sequential transitions with multiple possible decay channels resulting in distinct spectral features~\cite{MCCUTCHAN2015201}. The first transition has an energy of 32.2\,keV, with decay channels that produce either internal-conversion (IC) and Auger electrons (85\% probability) or an X-ray in addition to electrons (15\%). The subsequent transition has an energy of 9.4\,keV and is fast (sub-$\mu$s), emitting IC and Auger electrons (95\%) or a gamma (5\%). Our counters are not fast enough to distinguish the transitions; each \kr decay produces a single pulse.  The most probable decay products are a combination of IC and Auger electrons (i.e., no photons). Generally, the electrons deposit their full energies in the count gas (corrections for interactions with the wall are discussed in Sec.~\ref{sec:WT}), resulting in a prominent full-energy peak at 41.6\,keV. A second, smaller peak at 29.0\,keV in Fig.~\ref{fig:3detcomp} corresponds to decays in which the 12.6\,keV X-ray from the first transition escapes the counter, and there is a hint of a feature at 32.2\,keV in which the 9.4\,keV gamma from the second transition escapes.

The short \kr half-life represents a challenge for our measurement technique because a significant fraction of the sample decayed during the measurement period. To achieve our target counting statistics required loading of a relatively high \kr activity into the proportional counters, with initial count rates significantly larger than the low activities for which the system was originally designed.  
The measurement timing is also challenging due to the need to mix the emanated \kr with the P-10 count gas before loading the mix into the proportional counters. The gas was left to mix passively for one day, a conservative interval chosen to ensure a homogeneous mixture before loading. As a result, more than 99.99\% of the originally emanated \kr sample had decayed prior to loading the mixture into the proportional counters. 
The timing of this sequence had to be carefully coordinated to achieve an initial count rate in the range of about 10--20\,Hz in each counter.

\begin{figure}[t!]
    \centering
    \includegraphics[width=0.55\textwidth]{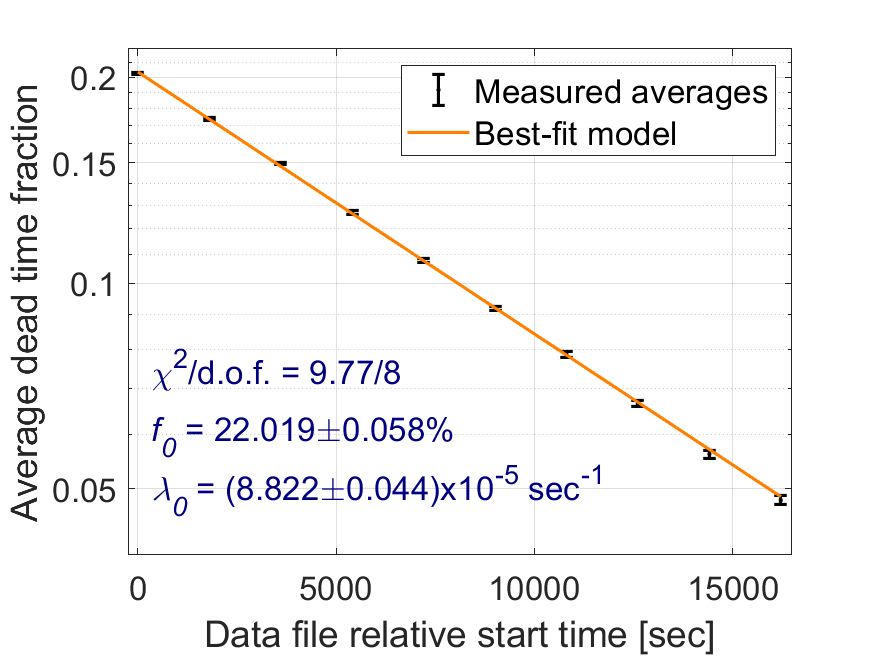}
    \caption{The average data-acquisition dead-time fraction for the \kr data files versus time since the start of the data-taking period. The dead-time fraction is well-modeled by an exponential with an initial fraction $f_0 \approx 22$\% and a decay constant 15\% smaller than that of the \kr decay.}
    \label{fig:deadtime}
\end{figure}

The high \kr count rate resulted in a nontrivial data acquisition dead time. The DAQ recorded the live time and the absolute start and stop times of each data file, from which the dead-time fraction as a function of real time was reconstructed. All three counters were read out by a common DAQ system that reads out every counter whenever any one of them triggers, so the dead time depends on the total rate across all counters and is common to all three. Figure~\ref{fig:deadtime} shows that the measured dead-time fraction decreased significantly during the data-taking period. The dead-time fraction is well-modeled by an exponential function: $f(t) =f_{0}e^{-\lambda_{0}t}$, where $f_{0}$ is the fraction at the start of the data-taking period and the decay constant $\lambda_{0}$ is 15\% smaller than the \kr decay constant. We used this model to estimate an effective mean life, which accounts for both the decay of the sample during the run and the dead time:
\begin{equation}
    \tau_{\mathrm{eff}} = \tau_{\mathrm{Kr}}\left( 1-e^{-T_{\mathrm{run}}/\tau_{\mathrm{Kr}}}\right) - \frac{f_0}{\lambda_0 + \lambda_{\mathrm{Kr}}}\left( 1-e^{-(\lambda_0 + \lambda_{\mathrm{Kr}})T_{\mathrm{run}}}\right),
\label{eq:lteff}
\end{equation}
where $\lambda_{\mathrm{Kr}}$ is the \kr decay constant, $\tau_{\mathrm{Kr}}=1/\lambda_{\mathrm{Kr}}$ is the corresponding mean life (2.686\,hours), and $T_{\mathrm{run}}$ is the real-time duration of the data-taking period. The first term is the decay-weighted live time of a perfectly live counter, and the second term is the (smaller) reduction due to dead time. For each counter, the number of events in the ROI is $N = R_0\,\tau_{\mathrm{eff}}$, where $R_0$ is the measured rate decay-corrected to the start of the data-taking period. Note that this apparent rate is not the fully corrected gas activity, the estimation of which is the subject of Sec.~\ref{sec:rate_analysis}. Equation~\ref{eq:lteff} yields $\tau_{\mathrm{eff}} = 1.9603 \pm 0.0017$ hours for a real-time data-taking period of $T_{\mathrm{run}} = 5.0050\pm0.0004$ hours. For comparison, truncating a dead-time-free measurement at $T_{\mathrm{run}}$ gives 2.270 hours, compared to the full mean life $\tau_{\mathrm{Kr}}$ of 2.686 hours, so dead time removes a further 0.309 hours (13.6\%). For $T_{\mathrm{run}}\to\infty$, the same dead-time parameters give $\tau_{\mathrm{eff}}=2.367$ hours, an 11.9\% reduction relative to $\tau_{\mathrm{Kr}}$.

\section{Results}\label{sec:results}

In this section, we detail our calculation of the expected \kr activity (Sec.~\ref{sec:exp_kr_activity}), our estimate of the wall-threshold correction factor (Sec.~\ref{sec:WT}), our analysis of the measured \kr activity (Sec.~\ref{sec:rate_analysis}), and the comparison of the measured and expected activities, which yields the emanation efficiency (Sec.~\ref{sec:efficiency}).

\subsection{Expected \kr activity}\label{sec:exp_kr_activity}
We calculated the expected \kr activity based on the HPGe measurement of the \rb activity as follows:
\begin{equation}
\widetilde{A}_{\rm Kr}(t_0) = \frac{\lambda_{\rm Kr}}{\lambda_{\rm Kr}-\lambda_{\rm Rb}} \times BR \times A_{\rm Rb}(t_{0,{\rm Rb}}) \times e^{-\lambda_{\rm Rb}\left(t_0-t_{0,{\rm Rb}}\right)},
\label{eq:expected}
\end{equation}
where $\lambda_{\rm Kr}$ and $\lambda_{\rm Rb}$ are the \kr and \rb decay constants, $BR$ is the \kr branching fraction, $t_{0}$ is the end of the emanation period (as defined in Sec.~\ref{sec:kr_sample_prep}), $t_{0,{\rm Rb}}$ is the time of the \rb measurement, and $A_{\rm Rb}(t_{0,{\rm Rb}})$ is the \rb activity at $t_{0,{\rm Rb}}$. The exponential term decay-corrects the \rb activity to time $t_{0}$, our chosen reference time. As noted in Sec.~\ref{sec:source_production}, the HPGe measurement of the \rb source was started on March 20, 2020; $t_{0,{\rm Rb}}$ is the decay-weighted midpoint of the 3 day measurement period. These quantities and their uncertainties are summarized in Table~\ref{tab:expected}.  When used in Eq.~\ref{eq:expected}, they yield an expected \kr activity $\widetilde{A}_{\rm Kr}(t_0) = 10.35\pm0.42$~MBq, where the uncertainty is dominated by contributions from the branching ratio (95.8\% of the total) and the \rb HPGe gamma-counting measurement (3.7\% of the total).  

\begin{table*}
   \centering
   \caption{Literature and measured quantities used to calculate the expected \kr activity according to Eq.~\ref{eq:expected}. Our chosen reference time $t_0$ is the end of the emanation period. Dates and times are Pacific Daylight Time (PDT). \label{tab:expected}}
\renewcommand{\arraystretch}{1.25}
\begin{tabular}{llll}
\hline \hline
  Quantity & Value & Uncertainty & Note \\
  \hline
  \rb decay constant, $\lambda_{\rm Rb}$ & $9.307\times10^{-8}$ s$^{-1}$ & $\pm0.12$\% & Ref.~\cite{MCCUTCHAN2015201}\\
  \kr decay constant, $\lambda_{\rm Kr}$ & $1.034\times10^{-4}$ s$^{-1}$ & $\pm0.10$\% & Ref.~\cite{Sentkerestiova:2018aa}\\
  Branching ratio, $BR$ & 0.76 & $\pm3.9$\% & Ref.~\cite{Sefcik:2023fdn}\\
  Reference time, $t_0$ & 11:15 am 5/1/2019 & $\pm2$ s & see Sec.~\ref{sec:kr_sample_prep}\\
  \rb count time, $t_{0,{\rm Rb}}$ & 2:19 am 3/22/2020 & $\pm$1 min & see Sec.~\ref{sec:exp_kr_activity}\\
  \rb activity, $A_{\rm Rb}(t_{0,{\rm Rb}})$ & 992 kBq & $\pm0.77$\% & see Sec.~\ref{sec:source_production}\\
  \hline \hline
\end{tabular}
\end{table*}

\subsection{Wall-threshold correction}\label{sec:WT}

Although the AGC technique circumvents the need for an explicit dead-volume correction, the detection efficiency is not perfect. A small correction is required to account for the well-known wall and threshold effects~\cite{10.1063/1.1745646,STANGA2002231}.  The wall effect accounts for decays that occur near the internal surface of the proportional counter's cylindrical tube---the wall---such that the decay products do not deposit sufficient energy in the count gas to be detected, instead depositing most of their energy in the inactive wall material. The threshold effect corresponds to decays for which the decay products deposit energies in the count gas between 0~keV and the analysis threshold. Because these two effects are intertwined, it is most straightforward to estimate a combined wall-threshold correction factor $\eta_{\mathrm{WT}}$.

\begin{figure}[t!]
    \centering
    \includegraphics[width=0.65\textwidth]{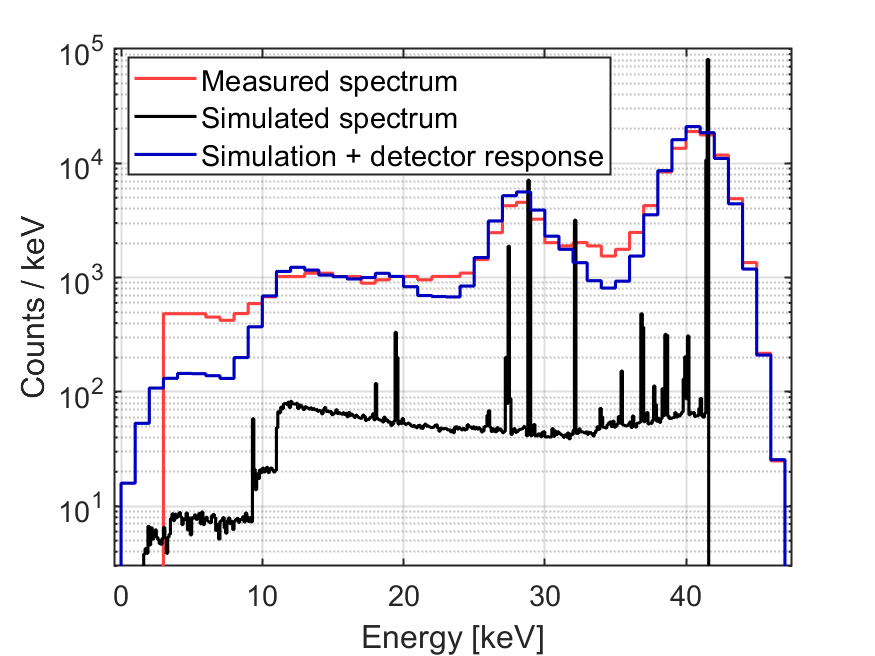}
    \caption{Comparison of the measured spectrum with the simulated spectrum along with the simulated spectrum smeared with counter response effects. The measured spectrum has a noticeable cut-off at approximately 3 keV; this is due to DAQ settings.}
    \label{fig:detector_response}
\end{figure}

Toward this end, we performed Monte Carlo simulations of the ULBPC response for \kr decays. The ULBPC simulation was initially developed to inform the design of the counters~\cite{aalseth2009}. For this work, we updated the code to use the {\sc Geant4} simulation framework~\cite{Geant-A,Geant-B,Geant-C} to model the proportional counter geometry and simulate radiation transport. 
 The \kr decay was defined using {\sc Geant4}'s General Particle Source and RadioactiveDecay modules.  The count gas, P-10, was defined in the counter construction source file, along with the length of the counter to be simulated.  Each simulation consisted of one million events for a given counter geometry, a count gas pressure of 3 atm (the load pressure $P$ used in our AGC measurements), and the \kr source. Figure~\ref{fig:detector_response} compares the measured and simulated spectra for a 100~cm$^3$ counter. 
 
 To better reflect the measured spectrum, a counter response model was applied to the simulated spectrum, including the effect of finite energy resolution, a nonlinearity correction to the energy scale, and a spectral-shape factor motivated by Ref.~\cite{tail-model}. The simulation, with the response model applied, gives 99.86\% of decays depositing more than 3\,keV, while linearly extending the measured spectrum to zero energy gives 98.89\%. We take the mean, $\eta_{\mathrm{WT}}=99.38\pm0.49\%$, with the uncertainty set to half the difference, which therefore covers the disagreement between simulation and data below 8\,keV. Partial charge collection near the ends and walls is represented by a tailing function. Simulations with the lengths of the shortest and longest counters give WT factors that differ by 0.002\%, so a common value is used for all three counters.

\subsection{\kr rate analysis}\label{sec:rate_analysis}
Precise measurement of the activity of a gas sample using a proportional counter typically requires characterization of the inactive region of the counter, often referred to as the ``dead volume''. The AGC method bypasses this requirement by measuring the sample with multiple counters of different lengths so that the activity can be inferred without having to know the counters’ common dead volume. The rates measured in the unequal-length counters are expected to follow a linear trend as a function of the loaded gas volumes. The slope of a linear fit to this trend provides an estimate of the specific activity of the sample. In this section, we detail our AGC analysis procedure and use of the results to estimate the absolute activity of our emanated \kr sample.

We made use of the Guide to the Expression of Uncertainty in Measurements (GUM) workbench\footnote{GUM Workbench Professional Version 2.4.1.406, \href{https://metrodata.de/ver24_en.html}{https://metrodata.de/ver24\_en.html}.} to perform  the AGC linear fit, estimation of the absolute \kr activity, and estimation of uncertainties. The GUM workbench provides standardized methods to define and propagate sources of uncertainty~\cite{gum}. Our conventions include referencing gas volumes to STP ($P_{0} = 750.06$~Torr, $T_0 = 273.15$~K) and correcting for the compressibility of the P-10 count gas using values from REFPROP\footnote{REFPROP version 10; \href{https://www.nist.gov/srd/refprop}{https://www.nist.gov/srd/refprop}.}.

\begin{figure}[t!]
    \centering
    \includegraphics[width=0.65\textwidth]{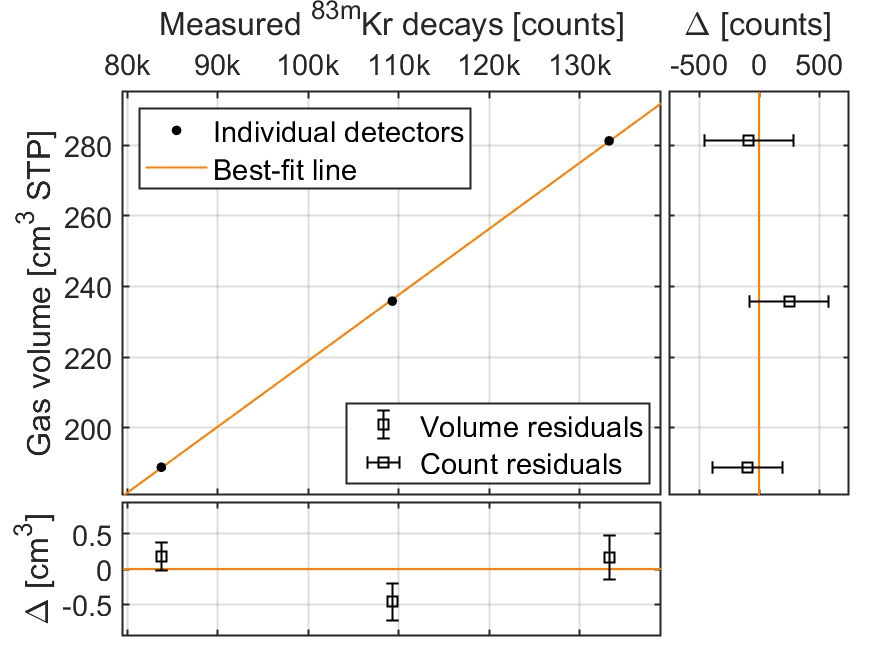}
    \caption{Gas volumes loaded into the unequal-length counters versus the measured number of \kr decays (black dots), compared to the best-fit line (orange). Measurement uncertainties in the main plot are comparable to the size of the dots.  The residuals with 1$\sigma$ uncertainties are shown in the bottom and right panels. The reciprocal of the best-fit slope provides an estimate of the number of detected \kr decays per cm$^3$ of P-10 at STP.}
    \label{fig:gum_plot}
\end{figure}

For each counter, the loaded gas volumes were calculated according to:
\begin{equation}
y_i = v_i\frac{P \times T_0 \times Z_0}{P_0 \times T \times Z},
\label{eq:y-values}
\end{equation}
where the index $i$ runs from 1 to 3 corresponding to the three counters. The calibrated counter volumes $v_i$, load pressure $P$, and load temperature $T$ are listed in Table~\ref{tab:volumes}. $Z=0.9978$ is the P-10 compressibility at the load temperature and pressure, while $Z_0 = 0.9990$ is the compressibility at STP. Figure~\ref{fig:gum_plot} shows these gas volumes plotted versus the associated number of counts in the \kr ROI (as described in Sec.~\ref{sec:prop_counting});\footnote{We measured backgrounds by loading the counters with only P-10; they make a trivial $\sim$0.03\% contribution to the ROI, but were nonetheless subtracted for the analysis shown in Fig.~\ref{fig:gum_plot}.} the trend is consistent with a linear hypothesis.  We performed a weighted linear regression to estimate the slope $m$, the reciprocal of which corresponds to the number of detected \kr decays per cm$^3$ of P-10 at STP. The best-fit (zero-count) intercept is an estimate of the counters' common dead volume. Generally, we expect the dead volume to depend on the isotope being measured. In the case of \kr we find a dead volume of $11.63\pm0.69$~cm$^3$.

The absolute activity of the emanated \kr was calculated from the ratio of the volume of the sample ($v_{\mathrm{total}}$) and the slope of the AGC fit ($m$) as follows:
\begin{equation}
A_{\rm Kr}(t_0) = \frac{v_{\mathrm{total}}}{m\,\tau_{\mathrm{eff}}\,\eta_{\mathrm{WT}}\,f_{b}}\,e^{\lambda_{\mathrm{Kr}}\left(t_{\mathrm{acq}}-t_0\right)},
\label{eq:Kr_activity}
\end{equation}
where $v_{\mathrm{total}}$ and $f_{b}$ are listed in Table~\ref{tab:volumes}, and the effective mean life $\tau_{\mathrm{eff}}$ is given by Eq.~\ref{eq:lteff}. The exponential term decay-corrects the rate to our reference time $t_0$, where $t_{\mathrm{acq}}$ is the \kr data-acquisition start time which was 3:41 pm PDT on May 2, 2019. Additionally, there is an efficiency factor $\eta_{\mathrm{WT}}$ to correct for the wall-threshold effect, which is estimated in Sec.~\ref{sec:WT}.  Using Eq.~\ref{eq:Kr_activity}, we determine the \kr activity to be $A_{\rm Kr}(t_0) = 10.09\pm0.16$~MBq at $t_0$, where the uncertainty is dominated by contributions from uncertainty in the \kr decay constant (49.9\%) and count statistics (34.5\%). The relatively large contribution from the decay constant is a result of decay-correcting the rate from $t_{\mathrm{acq}}$ to $t_0$, a period of time that is long compared to the \kr half-life and effectively amplifies the decay constant's uncertainty contribution through the exponential. Choosing $t_{\mathrm{acq}}$ as the reference time results in a lower relative uncertainty for $A_{\rm Kr}$. However, the uncertainty on the corresponding expected activity $\widetilde{A}_{\rm Kr}$ increases, because Eq.~\ref{eq:expected} has to be decayed by an exponential factor of $\exp\left(-\lambda_{Kr}\left(t_{\mathrm{acq}}-t_{0} \right) \right)$. As a result, shifting the reference time  does not change the uncertainty that we estimate for the  \kr emanation efficiency.

\subsection{Emanation efficiency}\label{sec:efficiency}
The ratio of the measured activity (Sec.~\ref{sec:rate_analysis}) to the expected activity (Sec.~\ref{sec:exp_kr_activity}) gives the emanation efficiency of the source, $A_{\rm Kr}(t_0)/\widetilde{A}_{\rm Kr}(t_0) = 10.09/10.35 = 97.5\pm4.3\%$. This is consistent with 100\%, lying $0.6\sigma$ below unity, so there is no evidence of \kr retention in the zeolite. The uncertainty is dominated by the \rb$\to$\kr branching ratio (3.9\%), which enters only the expected activity. The measured \kr activity (1.6\%) and the HPGe determination of the \rb activity (0.77\%) are subdominant, and with the branching ratio removed the same data would constrain the emanation efficiency to about 2\%. Sources of this design therefore deliver, within uncertainty, all of the \kr supported by their \rb inventory.

Earlier work on $^{83}$Rb sources using the same 5A zeolite inferred a lower emanation efficiency of at most about 80\%~\cite{Venos:2014aa}, deduced from the retention of $^{83\mathrm{m}}$Kr in the beads measured by in-situ gamma-ray spectroscopy while the source was open to continuous pumping. That indirect, relative measurement differs from the static comparison of absolute $^{83\mathrm{m}}$Kr and $^{83}$Rb activities reported here, and the source preparation also differed. In Ref.~\cite{Venos:2014aa}, $^{83}$Rb was delivered in a de-ionized water eluate onto 15 beads, which were dried at 320\,$^\circ$C for 3\,h and then conditioned for vacuum use by pumping with a turbomolecular pump, with or without heating to 230--320\,$^\circ$C for 3\,h. Our source was loaded from a 0.1\,M HCl solution, dried at 105\,$^\circ$C under nitrogen, stored in ambient air for 17 months, and then conditioned under vacuum for 96\,h at 200\,$^\circ$C, including approximately 100 helium pressure cycles to displace residual gas. Whether these differences in matrix, drying and conditioning account for the higher efficiency we observe has not been tested.

\section{Summary and Outlook}\label{sec:summary}
We have demonstrated a method to determine the absolute activity of gaseous \kr emanated from a parent source of \ce{^{83}Rb} implanted in zeolite beads. We manufacture the sources after a recipe of V\'{e}nos et al.~\cite{Venos:2005vn}, extended by a conditioning step in which the zeolite is baked under vacuum, purged repeatedly with helium and then stored sealed under vacuum. The procedure is now used routinely by us to produce calibration sources for cyclotron radiation emission spectroscopy experiments (Project~8 and He6-CRES), which require sources that emanate efficiently into vacuum. Established methods of counting with high-purity germanium detectors determined the activity of \ce{^{83}Rb}, and thus the maximum amount of \kr it could deliver. Techniques for absolute gas counting with unequal-length proportional counters developed for applications in nuclear treaty verification determined the absolute activity of \kr in sources derived from it. By comparing those results we find that sources prepared this way emanate \kr into vacuum with an efficiency of $97.5\pm4.3$\%, consistent with 100\%. Earlier work~\cite{Venos:2014aa} showed that the emanation depends strongly on the exposure history and environment of the source; this work shows that a source prepared for vacuum and kept there can be an efficient source of \kr for experiments that need it, and provides the means to verify that for other sources.

\section*{Acknowledgments}
This work was supported by the U.S.\ Department of Energy Office of Science Early Career Research Program through the Office of Nuclear Physics, and the Laboratory Directed Research and Development Program at Pacific Northwest National Laboratory, a multiprogram national laboratory operated by Battelle Memorial Institute for the U.S.\ Department of Energy under Contract No.\ DE-AC05-76RL01830.  The isotope(s) used in this research were supplied by the United States Department of Energy Office of Science by the Isotope Program in the Office of Nuclear Physics.

\bibliography{references}

\end{document}